\documentclass[pdflatex,sn-mathphys-num]{sn-jnl}

\usepackage{graphicx}%
\usepackage{multirow}%
\usepackage{amsmath,amssymb,amsfonts}%
\usepackage{amsthm}%
\usepackage{mathrsfs}%
\usepackage[title]{appendix}%
\usepackage{xcolor}%
\usepackage{textcomp}%
\usepackage{manyfoot}%
\usepackage{booktabs}%
\usepackage{algorithm}%
\usepackage{algorithmicx}%
\usepackage{algpseudocode}%
\usepackage{listings}%
\usepackage{subcaption}

\theoremstyle{thmstyleone}%
\theoremstyle{thmstyletwo}%

\theoremstyle{thmstylethree}%

\begin{document}

\title[Rupture Times of Fluctuating Thin Liquid Films: A Stochastic Stuart-Landau Approach]{Rupture Times of Fluctuating Thin Liquid Films: A Stochastic Stuart-Landau Approach}


\author[1]{\fnm{Toby} \sur{Kay}}\email{t.kay@imperial.ac.uk}

\author*[2]{\fnm{Serafim} \sur{Kalliadasis}}\email{s.kalliadasis@imperial.ac.uk}

\affil*[1]{\orgdiv{Complex Multiscale Systems Group, Department of Chemical Engineering}, \orgname{Imperial College London}, \orgaddress{\street{Exhibition Road}, \city{London}, \postcode{SW7 2AZ}, \country{United Kingdom}}}


\abstract{Thin-film rupture time dictates the dynamics of a host of nanoscale
applications involving dewetting and droplet formation. At the nanoscale,
rupture is strongly influenced by molecular-level thermal fluctuations.
This study investigates fluctuation effects in nanoscale liquid films close
to criticality. By applying a multiple-scales, weakly nonlinear analysis to
the stochastic thin-film equation, we derive a stochastic Stuart-Landau
equation that governs the amplitude of the dominant critical mode.
Following the primary instability, the rapid growth of this critical mode
triggers the onset of rupture, which is defined by the amplitude exceeding
a critical threshold. Utilising first-passage time theory for stochastic
processes, we obtain a closed-form analytical expression for the mean
rupture time. Fully nonlinear simulations of the stochastic thin-film
equation validate our analytical framework, demonstrating excellent
agreement across the critical regime.}

\maketitle

\section{Introduction}

Thin liquid films are ubiquitous across natural and technological systems,
with modelling frameworks tracing back to Reynolds~\citep{reynolds1885theory}
and advancing significantly since~\citep{oron1997long,bonn2009wetting,craster2009dynamics}. As features downsize to the nanoscale, as in recent advances in nanofluidics, traditional macroscopic models fail to capture the full dynamics. Crucially,
molecular fluctuations, typically ignored in classical formulations, come to
the fore as stochastic effects that necessitate appropriate fluctuating terms
in the governing equations~\citep{moseler2000formation,eggers2002dynamics}.
This motivated the stochastic thin-film (STF) equation, which incorporates
thermal fluctuations as an additional stochastic noise
term~\citep{mecke2005thermal,davidovitch2005spreading,grun2006thin,duran2019instability}. 

Thermal fluctuations significantly impact film dewetting at the
nanoscale~\citep{grun2006thin,fetzer2007thermal,nesic2015fully,duran2019instability}.
Film rupture constitutes the initial topological transition triggering
dewetting through hole growth, droplet formation and coarsening; the rupture time is therefore
an important quantity that gives valuable insight into the overall dewetting timescale. Physically,
the molecular-level fluctuation timescale is vastly separated from, and
shorter than, the macroscopic dewetting timescale.

In the deterministic regime, thin-film rupture and associated timescales have
been investigated analytically via weakly nonlinear analysis
(e.g.,~\citealt{erneux1993nonlinear,rubinstein2001dynamics,leshansky2005nonlinear,rubinstein2011rupture})
and through self-similar solutions or fully nonlinear simulations of the
governing equations
(e.g.,~\citealt{Zhang1999,Vayblat2001,ward2011interfacial,tseluiko2013homotopy,Michael2017,Michael2018,dallaston2019matched,dallaston2021regular,eggers2025free}).

Conversely, few studies have quantified stochastic rupture times. Existing
efforts rely either on linear stability
analysis~\citep{dhaliwal2024instability}, which neglects essential nonlinear
dynamics, or large-deviation theory~\citep{sprittles2023rogue}. The latter is
strictly limited far from criticality to the linearly stable regime, where
rare, anomalously large fluctuations drive rupture. A rational and systematic
investigation of the weakly nonlinear regime for the STF equation is still
lacking. While weakly nonlinear frameworks exist for other fluctuating
systems---such as the noisy
Kuramoto--Sivashinsky~\citep{pradas2011noise,Marc2012}, stochastic
Swift--Hohenberg~\citep{hohenberg1992effects}, and fluctuating Navier--Stokes
equations~\citep{ducimetiere2024noise}---our study introduces novel
methodologies yet to be explored in thin-film hydrodynamics.

Section~\ref{sec:linear} presents the linear stability analysis of the STF
equation. In \S~\ref{sec:weakly}, we conduct a weakly nonlinear analysis to
derive the stochastic amplitude equation. Section~\ref{sec:SL} utilises
first-passage time theory to analytically determine the mean rupture time,
which is validated against fully nonlinear STF simulations in
\S~\ref{sec:results}. Finally, concluding remarks are gathered in
\S~\ref{sec:conclusion}.

\section{Linear stability of the STF}\label{sec:linear}

Consider a two-dimensional Cartesian coordinate system $(x,z)$ with a flat
substrate lying along the $x$-axis, at $z=0$, in the periodic domain $[0,L]$.
Upon this substrate is a thin liquid film of height $z=h(x,t)$, governed by
the STF equation~\citep{duran2019instability},
\begin{equation}\label{eq:STF_dim}
    \partial_t h(x,t)=\partial_x \left[\frac{h^3(x,t)}{3\eta}\partial_x \left(\frac{\delta \mathcal{F}[h]}{\delta h(x,t)}\right)\right] + \partial_x \left[\sqrt{\frac{2k_B T h^3(x,t)}{3\eta}}\xi(x,t)\right],
\end{equation}
where $\eta$ is the liquid viscosity, $T$ is the temperature, and $k_B$ is
the Boltzmann constant. The term $\xi(x,t)$ is a Gaussian spatio-temporal
white noise with zero mean and the autocorrelation
\begin{equation}\label{eq:noise_correlation}
    \mathbb{E}\left[\xi(x,t)\xi(x',t')\right]=\delta(x-x')\delta(t-t').
\end{equation}
It was shown in~\citep{grun2006thin,duran2019instability} that Eq. (\ref{eq:STF_dim}) arises naturally from the long-wave limit of the incompressible fluctuating Navier-Stokes equations~\citep{landau1987fluid}, when one takes the so-called interface free-energy functional, or interfacial Hamiltonian, as~\citep{schick1990introduction,mitlin1993dewetting,boulter1995surface,mecke1999effective,duran2019instability}
\begin{equation}
    \mathcal{F}[h]=\int dx \left[\frac{\gamma}{2}|\partial_x h|^2 + f(h)\right].
\end{equation}
The first term accounts for surface tension $\gamma$, and the second
represents film-substrate interactions such that $\Pi(h)=-f'(h)$ is the
Derjaguin or disjoining pressure, with $f(h)$ the binding
potential~\citep{Andreas2014,Peter2021}. 

Alternatively, Eq. (\ref{eq:STF_dim}) may be derived by invoking mass conservation arguments along with the fluctuation-dissipation relation. That is, we may write the continuity equation for the film height in terms of the lateral flux, $j(x,t)$, as so
\begin{equation}\label{eq:continuity}
	\partial_t h(x,t)=-\partial_x j(x,t),
\end{equation}
where flux can be decomposed into a deterministic part and stochastic part, $j=j_\text{det}+j_\text{sto}$. The deterministic part of the flux is given as,
\begin{equation}\label{eq:det_flux}
    j_\text{det}(x,t)= -M(h)\partial_x \left(\frac{\delta \mathcal{F}[h]}{\delta h(x,t)}\right),
\end{equation}
where $M(h)=h^3/3\eta$ is the mobility, and accounts for the dissipation. Then from the fluctuation-dissipation relation, we require that
\begin{equation}
    \int dx' \int dt' \mathbb{E}\left[j_\text{sto}(x,t)j_\text{sto}(x',t')\right]=2k_BT M(h),
\end{equation} 
which with Eq. (\ref{eq:noise_correlation}) implies that the stochastic flux is,
\begin{equation}
    j_\text{sto}(x,t)=-\sqrt{2k_BT M(h)}\xi(x,t),
\end{equation}
which together with Eqs. (\ref{eq:continuity}) and (\ref{eq:det_flux}) gives the STF Eq. (\ref{eq:STF_dim}).

We set $\Pi(h)=-\kappa g(h)$, where
$g(h)$ can include attractive and repulsive forces, e.g.,
$g(h)=(h_0/h)^3-(h_0/h)^2$, or solely attractive forces, e.g.,
$g(h)=(h_0/h)^3$, such that $\kappa=A/(6\pi h_0^3)$ with $A$ denoting the
Hamaker constant and $h_0$ the equilibrium film
thickness~\citep{oron1997long}.

We non-dimensionalise Eq.~(\ref{eq:STF_dim}) using $\tilde{h}=h/h_0$,
$\tilde{x}=x/h_0$, and $\tilde{t}=t/t_0$ with $t_0=3\eta h_0/\gamma$,
yielding
\begin{equation}\label{eq:STF_non_dim}
    \partial_{\tilde{t}} \tilde{h}(\tilde{x},\tilde{t})=\partial_{\tilde{x}}\left[\tilde{h}^3 \partial_{\tilde{x}}
    \left( -\partial_{\tilde{x}}^2 \tilde{h}(\tilde{x},\tilde{t}) + \tilde{\kappa} \tilde{g}(\tilde{h}) \right) \right] +
    \partial_{\tilde{x}}\left[\sqrt{2 \tilde{\sigma} \tilde{h}^3(\tilde{x},\tilde{t})} \tilde{\xi}(\tilde{x},\tilde{t})\right],
\end{equation}
where $\tilde{g}(\tilde{h})=g(\tilde{h}h_0)$,
$\tilde{\kappa}=h_0\kappa/\gamma$, $\tilde{\sigma}=k_B T/(\gamma h_0^2)$, and
$\tilde{\xi}(\tilde{x},\tilde{t})=\sqrt{h_0 t_0} \xi(h_0 \tilde{x},t_0
\tilde{t})$. Dropping the tildes in Eq.~(\ref{eq:STF_non_dim}) provides the
fundamental dimensionless STF equation:
\begin{equation}\label{eq:STF}
    \partial_t h(x,t)=\partial_x \left[ h^3(x,t) \left(-\partial_x^3 h(x,t) + \kappa g'(h) \partial_x h(x,t) \right)\right] +
    \partial_x \left[\sqrt{2\sigma h^3(x,t)} \xi(x,t) \right].
\end{equation}

Linearising Eq.~(\ref{eq:STF}) for small fluctuations around the base state,
$h(x,t)=1+\delta h(x,t)$ with $\delta h \ll 1$, gives
\begin{equation}\label{eq:Fourier_STF}
    \partial_t \delta h(x,t)=\partial_x^2 \left[-\partial_x^2 \delta h(x,t) + \kappa g'(1)
    \delta h(x,t) \right] + \sqrt{2 \sigma} \partial_x \xi(x,t).
\end{equation}
Defining the Fourier transform $\widehat{\delta h}(q,t)=(2\pi)^{-1/2}
\int_{-\infty}^\infty dx e^{i q x} \delta h(x,t)$ with wavenumber $q$, we
transform Eq.~(\ref{eq:Fourier_STF}) to find
\begin{equation}\label{eq:STF_linear_solution}
    \widehat{\delta h}(q,t)=\widehat{\delta h}(q,0)e^{\omega(q)t} +
    i\sqrt{2 \sigma} q \int_0^t ds e^{\omega(q)(t-s)} \widehat{\xi}(q,s),
\end{equation}
governed by the dispersion relation
\begin{equation}\label{eq:dispersion}
    \omega(q)= - q^2 \left[q^2 + \kappa g'(1)\right].
\end{equation}
Equation~(\ref{eq:STF_linear_solution}) shows that the film is linearly
unstable when $\omega(q)>0$, identifying the critical wavenumber where the
film changes stability as
\begin{equation}
    q_c^2=-\kappa g'(1).
\end{equation}
While linear analysis determines these basic stability thresholds, thin-film
rupture is an inherently nonlinear process, necessitating the weakly
nonlinear regime developed next.

\section{Weakly-nonlinear analysis}\label{sec:weakly}

We now perform a weakly nonlinear analysis on Eq.~(\ref{eq:STF}) using the
method of multiple scales. Near the critical threshold, the dynamics are
dominated by the slow-timescale growth of the critical mode, analogous to the classical deterministic case~\citep{erneux1993nonlinear}. Where it was shown that without the inclusion of nonlinear terms the exponential growth of the critical mode leads to a significant underestimate of rupture times. Our primary objective is to derive a stochastic amplitude equation governing this critical mode, enabling us to investigate rupture times by associating the onset of rupture with the amplitude exceeding a defined threshold.

Imposing periodicity along the $x$-axis, we set $q_c=2\pi/\ell$, where $\ell
= L/h_0$ is the dimensionless domain length, yielding the critical
bifurcation parameter:
\begin{equation}
    \kappa_c=-4\pi^2/(\ell^2 g'(1)).
\end{equation}
Operating close to criticality, we expand the bifurcation parameter as
\begin{equation}\label{eq:bifurcation_parameter}
    \kappa=\kappa_c + \epsilon^2 \kappa_2,
\end{equation}
where $\epsilon\ll 1$ measures the distance from criticality. This expansion
is appropriate for a pitchfork bifurcation; alternative configurations (e.g.,
transcritical) would require an $\mathcal{O}(\epsilon)$
correction~\citep{Cross-Hohenberg1993}. We introduce the slow timescale $\tau
= \epsilon^2 t$ along with the asymptotic expansion of the film height:
\begin{equation}\label{eq:height_expansion}
    h(x,t)=1+\epsilon h_1(x,\tau)+\dots
\end{equation}

Following the standard multi-scale
procedure~\citep{bender2013advanced,rubinstein2011rupture}, we substitute
Eqs.~(\ref{eq:bifurcation_parameter}) and~(\ref{eq:height_expansion}) into
Eq.~(\ref{eq:STF}) and collect terms at successive orders of $\epsilon$. At
$\mathcal{O}(\epsilon)$, we obtain the linear homogeneous problem
$\mathcal{L} h_1(x,\tau) = \left[-\partial_x^4 + \kappa_c g'(1) \partial_x^2
\right] h_1(x,\tau) = 0$. Since $\omega(q_c)=0$, this yields the
leading-order solution
\begin{equation}\label{eq:h_1}
    h_1(x,\tau)=A(\tau)e^{i q_c x} + c.c.,
\end{equation}
where $A(\tau)$ is the complex amplitude, demonstrating that the differential
operator $\mathcal{L}$ has a one-dimensional (1D) null space spanned by
$h_1(x,\tau)$. To isolate the amplitude dynamics, we must evaluate up to
$\mathcal{O}(\epsilon^3)$ under a distinguished limit where noise enters to
leading order at $\mathcal{O}(\epsilon^3)$. Expressing the noise on the slow
timescale via $\xi(x,t)=\bar{\xi}(x,\tau)$ yields
$\mathbb{E}\left[\bar{\xi}(x,\tau)\bar{\xi}(x',\tau')\right]=\epsilon^2
\delta(x-x')\delta(\tau-\tau')$, implying the leading-order stochastic
contribution is $\partial_x \left[ \sqrt{2\sigma h^3} \xi \right] = \epsilon
\sqrt{2 \sigma} \partial_x \xi(x,\tau) + \dots$ Assuming $\sigma$ is
physically small such that
$\sigma=\epsilon^4\bar{\sigma}+\mathcal{O}(\epsilon^5)$—meaning
$(\kappa-\kappa_c)^2/\kappa_2^2 \sim \sigma$—this scaling remains highly
accessible experimentally. For instance, choosing $\epsilon=0.1$ yields
$\sigma \sim 10^{-4}$, matching a physical film with $h_0=40\ \text{nm}$,
$\gamma = 0.03\ \text{N/m}$, $T=330\ \text{K}$ and the Hamaker constant $A=2\times 10^{-20}\ \text{J}$~\citep{nesic2015fully}.

At $\mathcal{O}(\epsilon^2)$, the nonhomogeneous problem reads
$\mathcal{L}h_2(x,\tau)=\mathbb{F}_2(h_1)$, where
\begin{align}
    \mathbb{F}_2(h_1)=h_0^2 \left(\kappa_0 \left(3 f_1+f_2 h_0\right) (\partial_x h_1)^2+h_1 \left(\kappa_0 \left(3 f_1+f_2 h_0\right) \partial_x^2 h_1-3 \partial_x^4 h_1\right)-3 \partial_x^3 h_1 \partial_x h_1\right).
\end{align}

Substituting Eq.~(\ref{eq:h_1}) into the
inhomogeneous term and solving yields
\begin{equation}
    h_2(x,\tau)=-\frac{\left(3 \left(g'(h_0) \kappa_c+q_c^2\right)+g''(h_0) h_0 \kappa_c\right)A^2(\tau)}{2 h_0 \left(g'(h_0) \kappa_c+4 q_c^2\right)}e^{2 i q_c x}+ c.c.
\end{equation}
At $\mathcal{O}(\epsilon^3)$, we generate the nonhomogeneous system
$\mathcal{L}h_3(x,\tau)=\mathbb{F}_3(h_1,h_2,\xi)$, where $\mathbb{F}_3$ implicitly contains
the slow time derivative $\partial_\tau h_1$, with the full expression being
\begin{align}
    &\mathbb{F}_3(h_1,h_2,\xi)=-\partial_\tau h_1+\frac{1}{2} h_0 \Bigg[h_1^2 \left(\kappa_0 \left(6 f_1+6 f_2 h_0+f_3 h_0^2\right) \partial_x^2 h_1-6 \partial_x^4 h_1\right) \nonumber\\
    &+2 h_1  \left(\kappa_0 \left(6 f_1+6 f_2 h_0+f_3 h_0^2\right) \partial_x h_1{}^2+h_0 \left(\kappa_0 \left(3 f_1+f_2 h_0\right) \partial_x^2 h_2-3 \partial_x^4 h_2\right)-6 \partial_x^3 h_1 \partial_x h_1\right)\nonumber\\
    &+2 h_0 \Big(\partial_x^2 h_1 \left(\kappa_0 \left(3 f_1+f_2 h_0\right) h_2 +f_1 h_0  \kappa_2\right)+\partial_x h_1 \left(2 \kappa_0 \left(3 f_1+f_2 h_0\right) \partial_x h_2-3 \partial_x^3 h_2\right)\nonumber \\
    &-3 \partial_x h_2 \partial_x^3 h_1-3 h_2  \partial_x^4 h_1\Big)\Bigg].
\end{align}

The Fredh\"olm alternative solvability condition dictates that the right-hand
side must be orthogonal to the null space of the adjoint operator, requiring
$\langle \mathbb{F}_3, \psi\rangle=0$, under the standard $L^2$ inner product $\langle
f,\,g\rangle\equiv \frac{1}{\ell} \int_0^\ell f(x)g^*(x)dx$, for any two
functions $f(x), g(x) \in L^2$ with $^*$ denoting complex conjugation, and
$\psi$ is the null adjoint eigenfunction, $\mathcal{L}^\dag \psi=0$. Since
$\mathcal{L}$ is self-adjoint ($\mathcal{L}=\mathcal{L}^\dag$), we set the
adjoint eigenfunction to $\psi=e^{i q_c x}$. Projecting $\mathbb{F}_3$ onto $\psi$
yields the stochastic amplitude equation:
\begin{equation}\label{eq:amplitude_ip}
    \dot{A}(\tau)=\alpha A(\tau)+ \mu |A(\tau)|^2 A(\tau) + \sqrt{2 \bar{\sigma}}
    \left\langle \partial_x \xi(x,\tau), e^{i q_c x} \right\rangle,
\end{equation}
where $\alpha= \kappa_c \kappa_2 (g'(1))^2$ and $\mu=\frac{1}{6} \kappa_c^2
\left[(g''(1))^2+ 3 g'(1) g'''(1)\right]$ which agrees with the expressions for these parameters in ~\citep{rubinstein2011rupture}. Integrating
Eq.~(\ref{eq:amplitude_ip}) by parts simplifies the stochastic amplitude
equation to
\begin{equation}\label{eq:stoch_amplitude_xi}
    \dot{A}(\tau)=\alpha A(\tau)+ \mu |A(\tau)|^2 A(\tau) +
    \frac{i \sqrt{2 \bar{\sigma}} q_c}{\ell}  \int_0^\ell dx  e^{-i q_c x} \xi(x,\tau).
\end{equation}
Computing the autocorrelation of this complex noise projection using Eq.~(\ref{eq:noise_correlation})
yields 
\begin{equation}
    \frac{2\bar{\sigma} q_c^2}{\ell^2} \int_0^\ell dx \int_0^\ell dx' e^{-i q_c x} e^{i q_c x'}
\mathbb{E}\left[\xi(x,\tau)\xi(x',\tau')\right]=2D \delta(\tau-\tau'),
\end{equation}
where $D=\bar{\sigma} q_c^2/\ell$. Introducing a standard complex white noise $\eta(\tau)$ satisfying
$\mathbb{E}\left[\eta(\tau) \eta^*(\tau') \right]=\delta(\tau-\tau')$ allows us to cast the
amplitude evolution in the final form:
\begin{equation}\label{eq:stochastic_SL}
    \dot{A}(\tau)=\alpha A(\tau)+ \mu |A(\tau)|^2 A(\tau) + \sqrt{2D} \eta(\tau).
\end{equation}
Equation~(\ref{eq:stochastic_SL}) represents the stochastic Stuart-Landau
equation. Its deterministic counterpart has been found previously
across thin-film contexts
in~\citep{erneux1993nonlinear,rubinstein2000dynamics,rubinstein2001dynamics,leshansky2005nonlinear,rubinstein2011rupture}.
To track film rupture, the phase of $A(\tau)$ can be neglected, leaving the
magnitude $|A(\tau)|$ as the sole dynamical tracer for the onset of
topological transitions.

\section{Stochastic Landau equation and rupture time}\label{sec:SL}

Let us represent the magnitude of the amplitude as $R(\tau)=|A(\tau)|$. From
Eq.~(\ref{eq:stochastic_SL}), we seek a Langevin equation governing
$R(\tau)$. Because we are dealing with stochastic differential equations
(SDEs), we must employ stochastic calculus---specifically It\^{o}'s
lemma~\citep{gardiner1985handbook}---adopting the It\^{o} interpretation of
the noise in Eq.~(\ref{eq:STF}). Separating the amplitude into real and
imaginary parts, $A(\tau)=A_R(\tau)+i A_I(\tau)$ such that
$R(\tau)=\sqrt{A_R^2(\tau)+A_I^2(\tau)}$, the application of It\^{o}'s
formula (see Appendix~\ref{appA}) is akin to deriving an SDE for a Bessel
process of dimension $2$ (\citealt{martin2011first}; the Bessel process of
dimension $n$ defines the Euclidean norm of an $n$-dimensional Brownian
motion consisting of $n$ independent 1D Brownian motions), yielding the SDE:
\begin{equation}\label{eq:stochastic_Landau}
    \dot{R}(\tau)=\alpha R(\tau)+\mu R^3(\tau) +\frac{D}{2 R(\tau)}+\sqrt{D}\zeta(\tau),
\end{equation}
which is the stochastic Landau (SL) equation for $R$, where $\zeta(\tau)$ is a real Gaussian
white noise satisfying $\zeta(\tau)=\zeta^*(\tau)$ and
$\mathbb{E}[\zeta(\tau)\zeta(\tau')]=\delta(\tau-\tau')$.

We can now employ methods from stochastic processes to study thin-film
rupture times via Eq.~(\ref{eq:stochastic_Landau}). Although thin-film
rupture is a strongly nonlinear phenomenon, rupture very close to criticality
is dominated by the growth of the critical-mode
amplitude~\citep{erneux1993nonlinear}. Thus, one can define a critical
amplitude threshold, $R_c$, at which rupture is onset, making this analogous
to the first-passage problem in stochastic processes~\citep{redner2001guide}.
We seek the rupture time $\tau_\text{rup}$ (the ``first-passage time'') when
the amplitude hits the threshold, $R(\tau_\text{rup})=R_c$. This process can
be likened to a classical Brownian particle, $R(\tau)$, moving under an
external potential $V(R)=-\alpha R^2/2-\mu R^4/4-D\ln(R)/2$, whose Langevin
equation is Eq.~(\ref{eq:stochastic_Landau}), being absorbed when it reaches
$R=R_c$. Because the amplitude magnitude must remain non-negative, the origin
acts as a reflecting boundary~\citep{martin2011first}.

We focus on the mean rupture time (mean first-passage time),
$\mathbb{E}[\tau_\text{rup}]=T(R_0)$, for a given initial amplitude
$R(0)=R_0$. We note that a non-zero initial perturbation, $R_0$, is not needed to necessitate rupture, since fluctuations are present, but a non-zero $R_0$ does accelerate rupture. From first-passage process theory (see Appendix~\ref{appB}), the
equation governing $T(R_0)$ is:
\begin{equation}\label{eq:mfpt}
    -1= \left(\alpha R_0 + \mu R_0^3 +\frac{D}{2R_0}\right) T'(R_0)+ \frac{D}{2}  T''(R_0),
\end{equation}
supplemented by the absorbing condition $T(R_c)=0$ and the reflecting
condition $T'(0)=0$~\citep{martin2011first}.

To solve Eq.~(\ref{eq:mfpt}), we substitute $U(R_0)=T'(R_0)$, solve the
resulting first-order differential equation, and integrate to find the
solution $T(R_0)$:
\begin{equation}\label{eq:rupture_time}
    T(R_0)= \sqrt{\frac{2}{D \mu}} \int_{R_0}^{R_c} \frac{dR}{R} \left[\mathcal{D}
    \left(\frac{\alpha+\mu R^2}{\sqrt{2 D \mu}}\right)- \exp\left(-\frac{2\alpha R^2 +\mu R^4}{2D}\right)
    \mathcal{D}\left(\frac{\alpha}{\sqrt{2D\mu}}\right) \right],
\end{equation}
where $\mathcal{D}(x)=e^{-x^2}\int_0^x dy e^{y^2}$ is the Dawson
function~\citep{olver2010nist}. Therefore, the mean physical rupture time
close to criticality is given by $T(R_0)/\epsilon^2$. At criticality
($\kappa_2\to0$, implying $\alpha \to 0$), Eq.~(\ref{eq:rupture_time})
simplifies to:
\begin{align}
    T(R_0)&= \sqrt{\frac{2}{D \mu}} \int_{R_0}^{R_c} \frac{dR}{R} \mathcal{D}\left(\frac{\sqrt{\mu} R^2}{\sqrt{2 D}}\right) \nonumber \\
    &=\frac{1}{2D}\left[R_c^2 {}_2F_2\left(\frac{1}{2},1;\frac{3}{2},\frac{3}{2};-\frac{\mu R_c^4}{2D} \right) -
    R_0^2 {}_2F_2\left(\frac{1}{2},1;\frac{3}{2},\frac{3}{2};-\frac{\mu R_0^4}{2D} \right)\right],
\end{align}
where ${}_2F_2(a,b;c,d;z)$ is the hypergeometric
function~\citep{olver2010nist}. We next verify the analytical mean rupture
time expression, Eq.~(\ref{eq:rupture_time}), against full STF simulations.

\section{Results}\label{sec:results}

In the deterministic regime ($D\to 0$), the steady solutions of the SL
equation~(\ref{eq:stochastic_SL}) undergo a subcritical pitchfork bifurcation if
$\alpha>0$ and $\mu>0$, or a supercritical pitchfork bifurcation if $\alpha>0$ and
$\mu<0$. Consequently, rupture is inevitable in the subcritical regime,
whereas in the supercritical regime, nonlinearity may arrest the linear
instability growth and saturate it into stable, non-ruptured spatially
cellular configurations corresponding to corrugated
films~\citep{rubinstein2011rupture}. Rupture behavior is thus dictated by the
form of the disjoining pressure due to the dependence of $\mu$ on $g(h)$.
When considering purely attractive Van der Waals forces ($g(h)=1/h^3$), $\mu$
is always positive and rupture is inevitable for $\kappa>\kappa_c$.
Conversely, incorporating repulsive forces can render $\mu$ negative,
yielding stable non-ruptured profiles. Because our focus is film rupture, we
restrict the disjoining pressure to the purely attractive form
($g(h)=1/h^3$).

In the STF equation, thermal fluctuations mean that rupture is always
possible; absent an explicit cut-off, a finite probability invariably exists
that a fluctuation will grow large enough to cause
rupture~\citep{sprittles2023rogue}. While rupture is a rare event in
deterministically stable films, requiring anomalously large fluctuations, we
focus primarily on rupture driven by attractive disjoining pressure acting in
concert with thermal noise.

\begin{figure}
    \centering
    \begin{subfigure}[b]{0.45\textwidth}
        \centering
        \includegraphics[width=\textwidth]{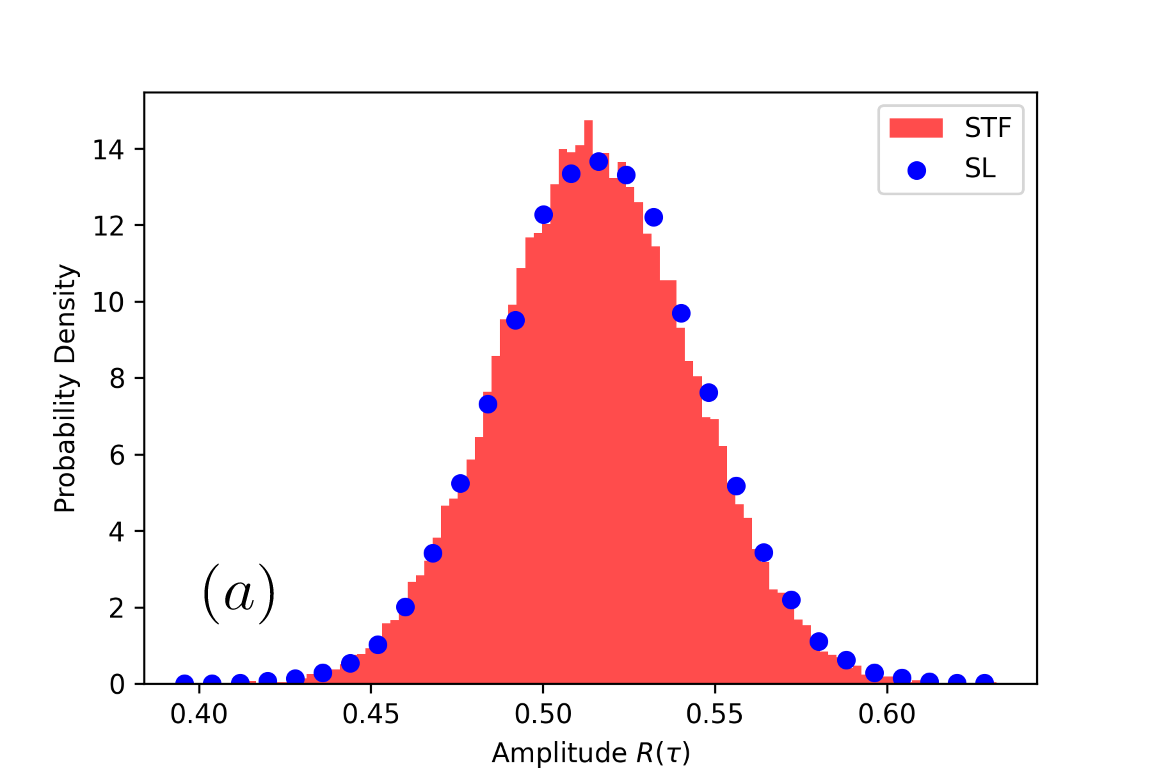}
        \phantomcaption
        \label{fig:STF_SL_compare}
    \end{subfigure}
    \begin{subfigure}[b]{0.45\textwidth}
        \centering
        \includegraphics[width=\textwidth]{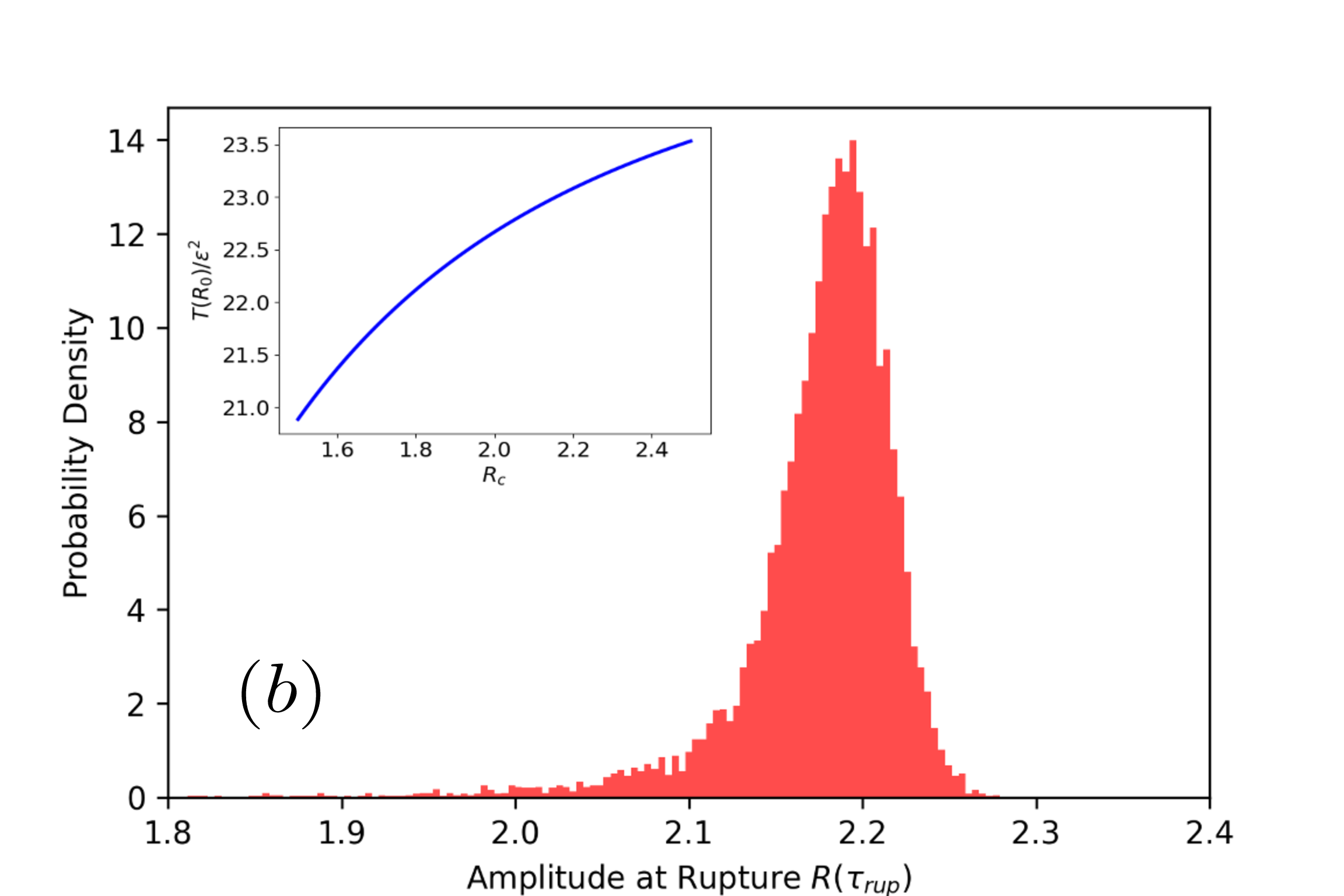}
        \phantomcaption
        \label{fig:rup_amplitude}
    \end{subfigure}
    \caption{Probability density of the critical-mode amplitude from simulation of the full STF equation~(\ref{eq:STF}) for $3 \times 10^4$ realisations.
    The initial profile is a uniform film with a sinusoidal perturbation, $h(x,0)=1+2\epsilon R_0 \cos(q_c x)$, where $R_0=0.5$ and $\epsilon=0.1$.
    The periodic domain length is $\ell=8$, the bifurcation parameter is $\kappa=\kappa_c+\epsilon^2$ ($\kappa_2=1$), and the noise
    strength is $\sigma=\epsilon^4$ ($\bar{\sigma}=1$). (a) Probability density of the critical-mode amplitude compared with the SL
    equation~(\ref{eq:stochastic_Landau}) for $5 \times 10^4$ realisations up to $\tau=1$. (b) Probability density of the critical-mode amplitude
    at the rupture time, $R(\tau_\text{rup})$. The inset shows how the mean rupture time, Eq. (\ref{eq:rupture_time}), varies with a changing critical amplitude, $R_c$.}
    \label{fig:STF}
\end{figure}

To validate the analytical mean rupture time, we compare
Eq.~(\ref{eq:rupture_time}) against simulations of the full STF
equation~(\ref{eq:STF}). The simulations employ a finite-difference scheme
with periodic boundary conditions and a Milstein stochastic time
integrator~\citep{mil1975approximate}. We verify this approach by comparing
Euler--Maruyama simulations of the amplitude SDE~(\ref{eq:stochastic_Landau})
with the critical-mode amplitude extracted directly from the full STF
equation~(\ref{eq:STF}). Figure~\ref{fig:STF_SL_compare} demonstrates an
excellent match.

\begin{figure}
    \centering
    \begin{subfigure}[b]{0.45\textwidth}
        \centering
        \includegraphics[width=0.95\textwidth]{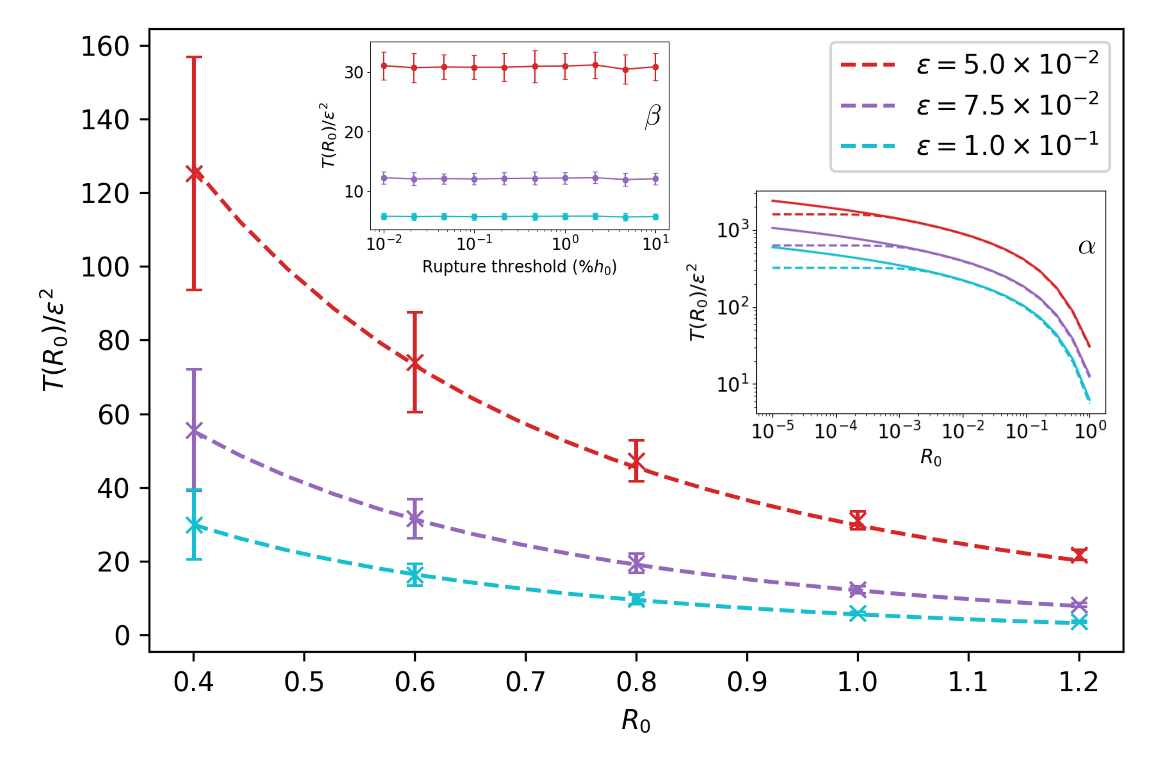}
        \caption{Mean rupture time vs $R_0$.}
        \label{fig:mfpt_R0}
    \end{subfigure}
    \begin{subfigure}[b]{0.45\textwidth}
        \centering
        \includegraphics[width=0.95\textwidth]{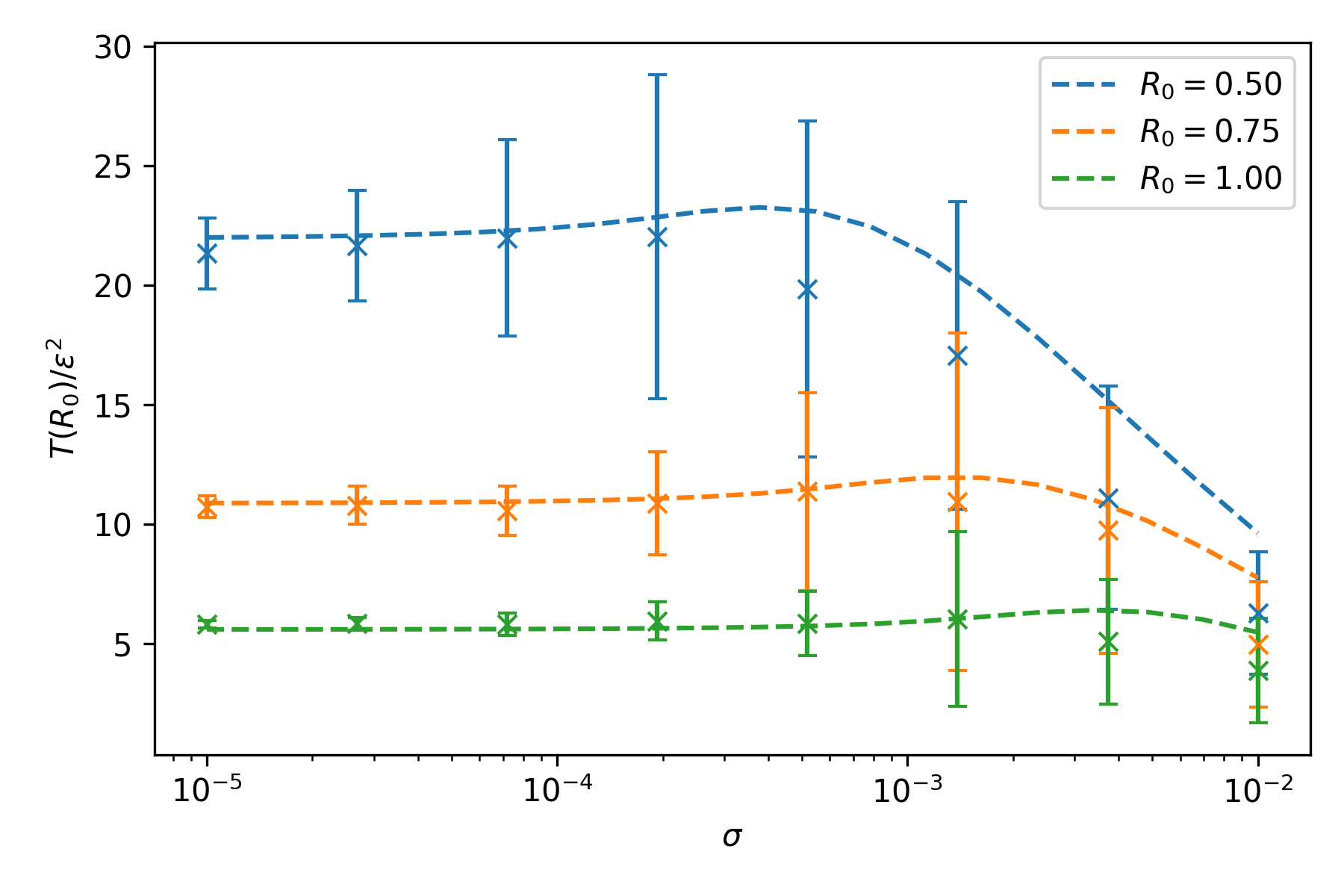}
        \caption{Mean rupture time vs $\sigma$.}
        \label{fig:mfpt_sig}
    \end{subfigure}
    \caption{Mean rupture time, $T(R_0)/\epsilon^2$, from Eq.~(\ref{eq:rupture_time}) compared with full
    STF simulations of Eq.~(\ref{eq:STF}), where error bars represent one standard deviation over $100$ runs.
    The initial condition is a uniform film with a sinusoidal perturbation, $h(x,0)=1+2\epsilon R_0 \cos(q_c x)$;
    domain length is $\ell=8$, and $\kappa=\kappa_c+\epsilon^2$ ($\kappa_2=1$). (a) Analytical mean rupture time
    versus initial amplitude $R_0$ for different $\epsilon$. For each case, critical amplitudes are
    fixed at $R_c=2.75, 2.25, 1.75$, respectively, and noise strength is $\sigma=\epsilon^4$ ($\bar{\sigma}=1$) i.e. at the largest order to be in the weak noise limit. Inset $\alpha$ shows the comparison with a deterministic film, given by the solid lines. Inset $\beta$ shows the sensitivity with respect to the numerical threshold for recording rupture as $\%$ of initial height, we take $R_0=1.0$.
    (b) Mean rupture time versus noise strength $\sigma$ for varying $R_0$, with $\epsilon=0.1$ and $R_c=1.75$.}
    \label{fig:mean_rupture_time}
\end{figure}

Rupture is recorded when the local film height falls below $0.1\%$ of the
initial height (see inset $\beta$ in Fig.~\ref{fig:mfpt_R0} to compare the robustness of this choice). Comparing Eq.~(\ref{eq:rupture_time}) to simulations requires
selecting a critical amplitude threshold, $R_c$, denoting the onset of
rupture. While $R_c$ cannot be determined explicitly from theory alone due to
parameter dependencies, its scale can be estimated from the weakly nonlinear
analysis, with simulations providing a precise value. We simulate
Eq.~(\ref{eq:STF}) over multiple realizations, track the amplitude of the critical mode at rupture which results in the distribution in Figure~\ref{fig:rup_amplitude}. From this we are able to glean an approximate value for $R_c$ from the left tail of the histogram, i.e. an amplitude just below the rupture amplitude due to the critical amplitude being the amplitude when rupture is onset, not the amplitude at the time of rupture. But further fitting may be required to achieve a precise value. As we show in the inset of Fig. \ref{fig:rup_amplitude}, the mean rupture time is not too sensitive to the value of $R_c$ across the rupture amplitude distribution.

The simulated mean rupture time is contrasted with the analytical
expression~(\ref{eq:rupture_time}) in Figure~\ref{fig:mean_rupture_time}.
Figure~\ref{fig:mfpt_R0} plots these times against the initial amplitude
$R_0$ for varying $\epsilon$. The analytical predictions match the
simulations excellently, capturing the expected increase in mean rupture time
and variance as $R_0$ decreases. The larger variance at small $R_0$ stems
from the multiplicity of paths the amplitude can explore prior to reaching
the threshold when starting far from the rupture boundary, increasing its
susceptibility to noise. In inset $\alpha$ we plot the mean rupture time of the STF equation compared to the rupture time when there is no noise as shown in \citep{rubinstein2011rupture}, which is given by the expression $1/(2\alpha)\ln\left(1+\alpha(R_0^{-2}-R_c^{-2})/\mu\right)$. As one can see in Fig.~\ref{fig:mfpt_R0}, in the stochastic case the mean rupture time plateaus to a constant value as $R_0\to 0$, whereas in the deterministic case the rupture time tends to infinity. As for no initial perturbation a deterministic film will stay perfectly flat, whereas if noise is present, this will destabilise the film to rupture. For nonzero $R_0$, one can see that the presence of noise marginally accelerates the rupture. Outside the weak noise limit, this acceleration is more profound \citep{duran2019instability}.

Figure~\ref{fig:mfpt_sig} displays the mean rupture
time against noise strength $\sigma$ for different $R_0$. The agreement is
satisfactory for small $\sigma$, but Eq.~(\ref{eq:rupture_time})
overestimates the mean rupture time as noise increases, though it still
accurately captures the qualitative trend. This divergence is expected: the
validity of the SL equation~(\ref{eq:stochastic_SL}) breaks down when noise
reaches $\sigma \sim \mathcal{O}(\epsilon^3)$, which is where the weak noise limit becomes invalid. Accounting for higher noise
levels requires embedding stochastic terms directly into the lower-order
equations of the multi-scale derivation, posing significant analytical
challenges. Additionally, Figure~\ref{fig:mfpt_sig} suggests a subtle
dependence of $R_c$ on $R_0$; nonetheless, holding $R_c$ constant across
$R_0$ effectively replicates the physical behavior of the system.

\begin{figure}
    \centering
    \begin{subfigure}[b]{0.45\textwidth}
        \centering
        \includegraphics[width=\textwidth]{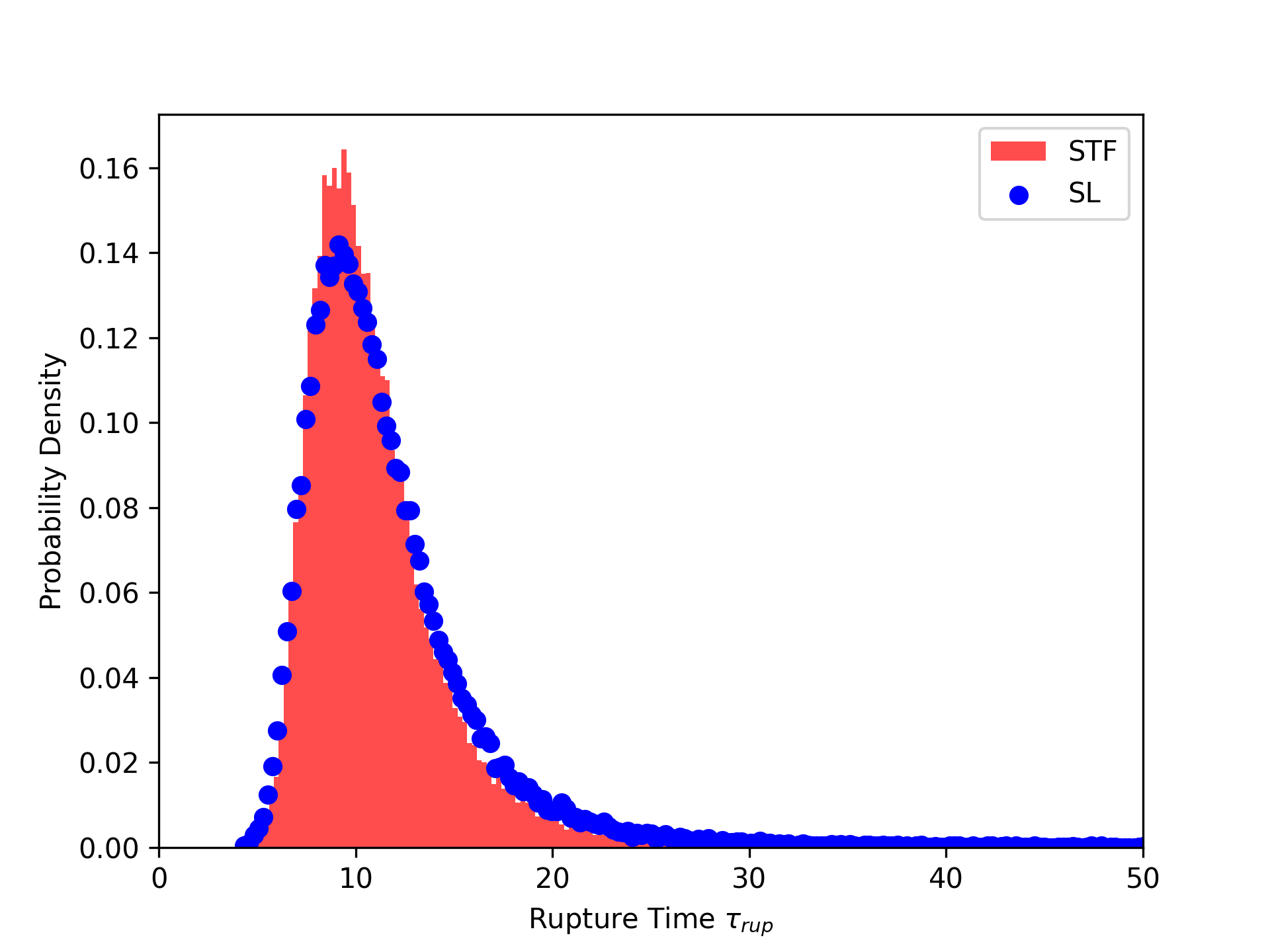}
        \caption{$\sigma=5\epsilon^4$}
        \label{fig:fpt_5}
    \end{subfigure}
    \begin{subfigure}[b]{0.45\textwidth}
        \centering
        \includegraphics[width=\textwidth]{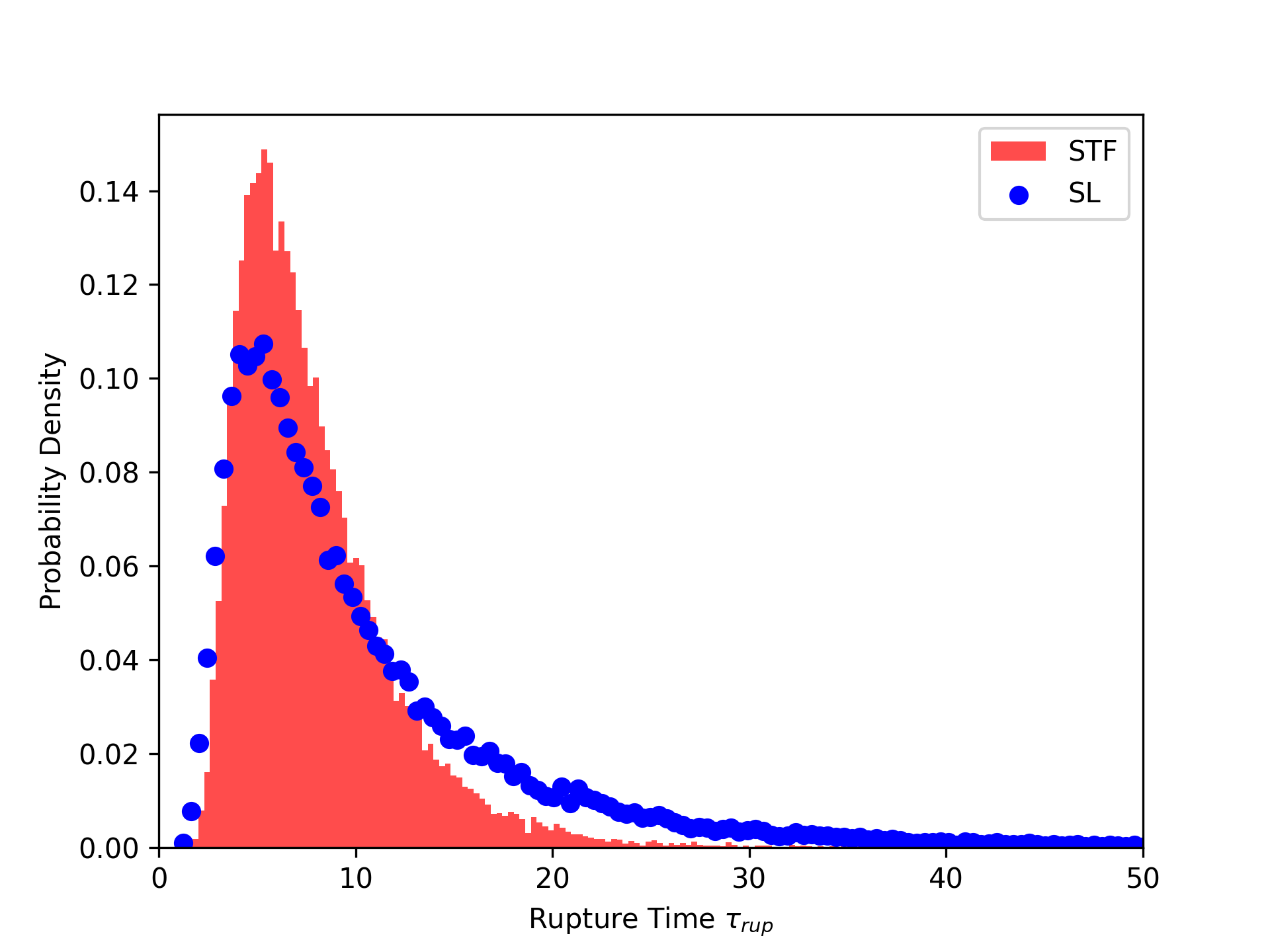}
        \caption{$\sigma=5\epsilon^3$}
        \label{fig:fpt_50}
    \end{subfigure}
    \caption{Rupture-time distributions from the full STF equation~(\ref{eq:STF}) compared
    with the amplitude SDE~(\ref{eq:stochastic_Landau}) for different noise strengths. The
    initial profile is $h(x,0)=1+2\epsilon R_0 \cos(q_c x)$, with $R_0=0.75$, $\epsilon=0.1$, and $R_c=1.75$.
    Data are compiled over $3\times 10^4$ and $5 \times 10^4$ realizations, respectively.}
    \label{fig:FPT}
\end{figure}

Figure~\ref{fig:FPT} demonstrates that the probability distribution of
rupture times is well captured by the amplitude
SDE~(\ref{eq:stochastic_Landau}). Specifically, comparing the probability
densities of rupture times from Eq.~(\ref{eq:STF}) with first-passage events
of the amplitude SDE hitting $R_c$ reveals an excellent match in
Figure~\ref{fig:fpt_5}. This close agreement is expected within the valid
regime of the weakly nonlinear analysis. However, as noise strength increases
beyond the order-of-magnitude scaling $\sigma \sim \mathcal{O}(\epsilon^4)$,
larger discrepancies emerge. As shown in Figure~\ref{fig:fpt_50}, the
amplitude SDE overestimates the tail of the distribution and shifts the mean
to higher values because it lacks higher-order noise corrections, consistent
with Figure~\ref{fig:mfpt_sig}. Nevertheless, across the weakly nonlinear
regime, the amplitude SDE~(\ref{eq:stochastic_Landau}) provides a highly
accurate, computationally efficient alternative to full STF simulations. Finally, we note that the shape of the distributions in Fig.~\ref{fig:FPT} help explain the interesting phenomena in Fig.~\ref{fig:mfpt_sig}. Where, as noise strength increases the mean rupture time slightly increases before decreasing. As one can see, the variance reaches a maximum value around this peak. Due to the asymmetric shape of the distributions in Fig.~\ref{fig:FPT}, the mean is skewed upwards by the right tail. We suspect that this tail is formed by there being some rare events where the noise is just strong enough that the growth of the critical mode amplitude is briefly suppressed, but not so strong that other modes are excited, and the film ruptures rapidly, leading to the observed marginally prolonged mean rupture times at intermediate noise strengths.

\section{Conclusion}\label{sec:conclusion}

We have developed a weakly nonlinear framework for the STF
equation~(\ref{eq:STF}) to derive an SL equation~(\ref{eq:stochastic_SL})
governing the critical-mode amplitude near criticality. Utilising It\^{o}'s
lemma, we obtained an amplitude-magnitude SDE~(\ref{eq:stochastic_Landau})
and applied first-passage time theory to derive a closed-form analytical
expression for the mean rupture time. This framework relies on a critical
amplitude threshold denoting the onset of rupture, which we successfully
inferred across parameter spaces using full STF simulations. Within the
weakly nonlinear regime, the analytical predictions show excellent agreement
with fully nonlinear simulations of Eq.~(\ref{eq:STF}), confirming that the
amplitude SDE can be rigorously employed to investigate rupture in
fluctuating thin films.

This systematic framework can be readily extended to quantify rupture times
across more complex fluctuating thin-film configurations, including
configurations incorporating base slip~\citep{zhang2020nanoscale}, correlated
noise~\citep{diez2016metallic}, surfactant
transport~\citep{leshansky2005nonlinear,kay2026orientable}
, binary mixtures~\citep{Thiele2013},
or evaporation~\citep{Thiele2010,kay2026microscopic}. The multi-scale derivation detailed in
\S~\ref{sec:weakly} can be mirrored in these scenarios to yield structurally
identical SL equations, where the analytical mean rupture
time~(\ref{eq:rupture_time}) remains invariant under modified definitions of
$\alpha$, $\mu$, and $D$. Furthermore, this predictive framework is widely
applicable to probing fluctuation-induced effects in other topological
transitions of interfacial fluid dynamics, such as liquid-jet
breakup~\citep{moseler2000formation,eggers2002dynamics} and film healing or
rewetting timescales~\citep{Zhong2018b}.

Further, it would be interesting to expand this framework to more realistic scenarios, such as three-dimensional films. In this case our formalism may be readily applied to radially symmetric thin films, as the STF equation reduces to a two-dimensional form in terms of the radial distance. As this equation will be of a different form to that of Eq. (\ref{eq:STF_dim}), the corresponding SL equation will be different, but one may still employ standard first-passage theory for one-dimensional stochastic processes. In the more realistic case in which this symmetry is not present, such that more complex hole formation occurs, one may have to derive a number of coupled SL equations to investigate the growth of the instability (see e.g. ~\citep{tian2003nonlinear}). This would mean that the standard tools for one-dimensional first-passage processes cannot be employed, and an analytical solution seems very likely unobtainable. However, these coupled SL equations are far more computationally efficient to simulate as compared to the full STF, and as we have shown, may be able to accurately represent rupture time distributions, and thus this would be a worthwhile endeavour. Finally, it would also be of interest to investigate if our formalism is applicable to the stable regime. In this case, rupture occurs when a large fluctuation perturbs the film into instability. In the weak noise limit, this is a rare event, and thus large deviation theory may be used with the SL equation to obtain an analytic approximate for the rupture time distribution. However, this relies on the rupture mechanism being that of the growth of the critical mode, which is not guaranteed---thus we leave this investigation for future studies.

\vspace{0.2cm}

\noindent {\bf Funding}. We acknowledge financial support by the ERC-EPSRC
Frontier Research Guarantee through Grant No. 588 EP/X038645, ERC through
Advanced Grant No. 247031, and EPSRC Grant Nos. EP/L025159 and EP/L020564.

\vspace{0.125in} \noindent {\bf Declaration of Interests}. The authors report
no conflict of interest.

\begin{appendices}
\section{Derivation of the SL equation}\label{appA}

Here we derive the amplitude-magnitude SDE~(\ref{eq:stochastic_Landau}) from
the complex SL equation~(\ref{eq:stochastic_SL}). Decomposing the complex
amplitude into its real and imaginary parts, $A(\tau)=A_R(\tau)+i A_I(\tau)$,
and expressing the complex white noise via two independent real white noise
terms as $\eta(\tau)=2^{-1/2}(\eta_R(\tau)+i \eta_I(\tau))$---where
$\mathbb{E}[\eta_R(\tau)\eta_R(\tau')]=\delta(\tau-\tau')$ and
$\mathbb{E}[\eta_I(\tau)\eta_I(\tau')]=\delta(\tau-\tau')$---yields the
coupled SDE system:
\begin{align}
    \frac{d}{d\tau}
    \begin{pmatrix}
        A_R(\tau)\\
        A_I(\tau)
    \end{pmatrix}
    = (\alpha +\mu |A(\tau)|^2)
    \begin{pmatrix}
        A_R(\tau)\\
        A_I(\tau)
    \end{pmatrix}
    + \sqrt{D}
    \begin{pmatrix}
        1 & 0\\
        0 & 1
    \end{pmatrix}
    \begin{pmatrix}
        \eta_R(\tau)\\
        \eta_I(\tau)
    \end{pmatrix}.
\end{align}
Defining the magnitude $R(\tau)=\sqrt{A_R^2(\tau)+A_I^2(\tau)}$ and applying
It\^{o}'s lemma~\citep{gardiner1985handbook}, we obtain
\begin{align}\label{eq:stoch_Landau_deriv}
    \dot{R}(\tau)=\alpha R(\tau) +\mu R^3(\tau)
    +\frac{D}{2 R(\tau)} +\frac{\sqrt{D}}{R(\tau)}\left[A_R(\tau)\eta_R(\tau)+A_I(\tau)\eta_I(\tau)\right],
\end{align}
with the $D/2R(\tau)$ term coming from the It\^{o} correction term which arises due to the quadratic variation of the Wiener process.
The noise structure can be simplified by computing its autocorrelation:
\begin{align}
    &\mathbb{E}\left[\frac{\sqrt{D}}{R(\tau)}\left(A_R(\tau)\eta_R(\tau)+A_I(\tau)\eta_I(\tau)\right)
    \frac{\sqrt{D}}{R(\tau)} \left(A_R(\tau')\eta_R(\tau')+A_I(\tau')\eta_I(\tau') \right)\right]\nonumber \\
    &=D\left( \frac{A_R(\tau)A_R(\tau')}{R(\tau)R(\tau')}  \mathbb{E}[\eta_R(\tau)\eta_R(\tau')] +
    \frac{A_I(\tau)A_I(\tau')}{R(\tau)R(\tau')}  \mathbb{E}[\eta_I(\tau)\eta_I(\tau')]\right)=D \delta(\tau-\tau').
\end{align}
Introducing a standard real Gaussian white noise $\zeta(\tau)$ satisfying
$\mathbb{E}[\zeta(\tau)\zeta(\tau')]=\delta(\tau-\tau')$ allows us to
replace the stochastic term in Eq.~(\ref{eq:stoch_Landau_deriv}) with $\sqrt{D}\zeta(\tau)$,
directly establishing Eq.~(\ref{eq:stochastic_Landau}).

\section{Derivation of mean rupture time equation}\label{appB}

Here we present a concise derivation of the mean first-passage time
equation~(\ref{eq:mfpt}). Consider a general stochastic process governed by
the Langevin equation
\begin{equation}\label{eq:Langevin}
    \dot{R}(\tau)=-V'(R) + \sqrt{D}\zeta(\tau),
\end{equation}
where $V(R)$ is an external potential. The transition probability density
$P(R,\tau|R_0)$ to find a particle at location $R$ at time $\tau$ given an
initial position $R_0$ at $\tau=0$ ($P(R,0|R_0)=\delta(R-R_0)$) satisfies the
Fokker--Planck (forward Kolmogorov) equation~\citep{gardiner1985handbook}:
\begin{equation}
    \partial_\tau P(R,\tau|R_0)=\partial_R \left[V'(R)+\frac{D}{2}\partial_R\right]P(R,\tau|R_0).
\end{equation}
Equivalently, the transition probability satisfies the backward Kolmogorov
equation~\citep{gardiner1985handbook}:
\begin{equation}\label{eq:backward_Kolmogorov}
    \partial_\tau P(R,\tau|R_0)=\left[-V'(R_0)\partial_{R_0} +\frac{D}{2}\partial_{R_0}^2\right]P(R,\tau|R_0).
\end{equation}
Introducing an absorbing boundary at $R_c$ imposes the condition
$P(R,\tau|R_c)=0$. Under this boundary condition, the survival
probability—representing the likelihood that a particle starting at $R_0$ has
not reached $R_c$ up to time $\tau$—is defined as $S(\tau|R_0)=\int_0^{R_c}dR
P(R,\tau|R_0)$. Integrating Eq.~(\ref{eq:backward_Kolmogorov}) yields the
governing equation for the survival probability:
\begin{equation}\label{eq:survival}
    \partial_\tau S(\tau|R_0)=\left[-V'(R_0)\partial_{R_0}+\frac{D}{2}\partial_{R_0}^2\right]S(\tau|R_0),
\end{equation}
subject to the absorbing boundary condition $S(\tau|R_c)=0$ and the initial
condition $S(0|R_0)=1$.

The mean first-passage time is defined as $T(R_0)=\int_0^\infty d\tau
S(\tau|R_0)$. Integrating Eq.~(\ref{eq:survival}) with respect to $\tau$,
applying the initial condition, and enforcing $\lim_{\tau \to \infty}
S(\tau|R_0)=0$ yields:
\begin{equation}
    -1=-V'(R_0)\partial_{R_0} T(R_0) + \frac{D}{2}\partial_{R_0}^2 T(R_0),
\end{equation}
with $T(R_c)=0$. Substituting the specific thin-film potential $V(R)=-\alpha
R^2/2-\mu R^4/4-D\ln(R)/2$ directly establishes Eq.~(\ref{eq:mfpt}).

\end{appendices}


\bibliography{sn-bibliography}

\end{document}